\documentclass[aps,prl,reprint,amsmath,amssymb,superscriptaddress,floatfix]{revtex4-2}
\usepackage{mathtools,booktabs,microtype,graphicx}
\DeclareMathSizes{8}{8}{5.3}{5}
\usepackage{xcolor}
\definecolor{deepblue}{HTML}{135875}
\usepackage[colorlinks=true,citecolor=deepblue,linkcolor=deepblue,urlcolor=deepblue]{hyperref}
\hypersetup{pdftitle={Conformal Embeddings from the Magic Triangle at Negative Levels},pdfauthor={Kimyeong Lee and Kaiwen Sun}}
\newcommand{\Hh}{\mathcal H}
\newcommand{\Fock}{\mathcal F}
\newcommand{\lead}[1]{\emph{#1.}---}
\newcommand{\pairmark}[1]{\textcolor{deepblue}{\boldsymbol{#1}}}
\allowdisplaybreaks[1]

\makeatletter
\let\auto@bib@innerbib\@empty
\let\@bibdataout@init\@empty
\let\write@bibliographystyle\@empty
\makeatother
\begin{document}

\title{Conformal Embeddings from the Magic Triangle at Negative Levels}
\author{Kimyeong Lee}
\email{klee@bimsa.cn}
\affiliation{Beijing Institute of Mathematical Sciences and Applications (BIMSA), Huairou District, Beijing 101408, China}
\author{Kaiwen Sun}
\email{kwsun@ustc.edu.cn}
\affiliation{School of Mathematical Sciences, University of Science and Technology of China, Hefei 230026, Anhui, China}

\begin{abstract}
The Cvitanovi\'c--Deligne exceptional series links two-dimensional rational conformal field theories to the vertex operator algebras of four-dimensional $\mathcal N=2$ superconformal theories. At levels $1$ and $-1-h^\vee/6$ the vacuum characters of the series obey second-order modular linear differential equations. The magic triangle unifies this series with the Freudenthal--Tits magic square of supergravity symmetries. We use the magic triangle to give a uniform construction of conformal embeddings at negative levels and determine the branching rules.
\end{abstract}
\maketitle

The Cvitanovi\'c--Deligne exceptional series \cite{Cvitanovic:2008,Deligne:1996} of simple Lie algebras
$$
 A_1,\quad A_2,\quad G_2,\quad D_4,\quad F_4,\quad E_6,\quad E_7,\quad E_8
$$
appears in many areas of theoretical physics. The dimensions of these Lie algebras are given by a single function of their dual Coxeter numbers $h^\vee$,
\begin{equation}
 \dim\mathfrak g=\frac{2(5h^\vee-6)(h^\vee+1)}{h^\vee+6}.
 \label{eq:deligne}
\end{equation}
In two-dimensional conformal field theory (CFT), the series arises in the classification of rational theories with two independent characters. Mathur, Mukhi and Sen \cite{MathurMukhiSen:1988} found the level-one Wess--Zumino--Witten characters from $A_1$ through $E_7$ among the solutions of second-order modular linear differential equations (MLDEs).
The $E_8$ theory has a single character which also satisfies the second-order MLDE. The other theories form coset pairs in $(E_8)_1$. For example, the commutant of $(G_2)_1$ is $(F_4)_1$. Several level-one vacuum characters also arise as traces of the BPS monodromy in Argyres--Douglas theories \cite{KimSong:2025}.

\begin{table}[t]
\caption{\label{tab:lie-triangle}The magic triangle of Lie algebras. The exceptional series runs along the bottom and right edges. The entries in bold form the Freudenthal--Tits magic square. $U_1$ denotes
one abelian current.}
\centering
\small
\setlength{\tabcolsep}{0pt}
\renewcommand{\arraystretch}{1.28}
\newcommand{\tc}[1]{\makebox[.114\columnwidth][c]{#1}}
\begin{tabular}{@{}*{8}{c}|@{\hspace{3pt}}c@{}}
\toprule
\tc{} & \tc{} & \tc{} & \tc{} & \tc{} & \tc{} & \tc{} & \tc{$A_1$} & $1/3$\\
\tc{} & \tc{} & \tc{} & \tc{} & \tc{} & \tc{} & \tc{$U_1$} & \tc{$A_2$} & $1/2$\\
\tc{} & \tc{} & \tc{} & \tc{} & \tc{} & \tc{} & \tc{$A_1$} & \tc{$G_2$} & $2/3$\\
\tc{} & \tc{} & \tc{} & \tc{} & \tc{} & \tc{$U_1^2$} & \tc{$A_1^3$} & \tc{$D_4$} & $1$\\
\tc{} & \tc{} & \tc{} & \tc{} & \tc{$\pairmark{A_1}$} & \tc{$\pairmark{A_2}$} & \tc{$\pairmark{C_3}$} & \tc{$\pairmark{F_4}$} & $3/2$\\
\tc{} & \tc{} & \tc{} & \tc{$U_1^2$} & \tc{$\pairmark{A_2}$} & \tc{$\pairmark{A_2^2}$} & \tc{$\pairmark{A_5}$} & \tc{$\pairmark{E_6}$} & $2$\\
\tc{} & \tc{$U_1$} & \tc{$A_1$} & \tc{$A_1^3$} & \tc{$\pairmark{C_3}$} & \tc{$\pairmark{A_5}$} & \tc{$\pairmark{D_6}$} & \tc{$\pairmark{E_7}$} & $3$\\
\tc{$A_1$} & \tc{$A_2$} & \tc{$G_2$} & \tc{$D_4$} & \tc{$\pairmark{F_4}$} & \tc{$\pairmark{E_6}$} & \tc{$\pairmark{E_7}$} & \tc{$\pairmark{E_8}$} & $5$\\
\midrule
\tc{$1/3$} & \tc{$1/2$} & \tc{$2/3$} & \tc{$1$} & \tc{$3/2$} & \tc{$2$} & \tc{$3$} & \tc{$5$} & $\nu\backslash\mu$\\
\bottomrule
\end{tabular}
\end{table}

The Cvitanovi\'c--Deligne exceptional series also appears in four-dimensional $\mathcal N=2$ superconformal field theories (SCFTs). The Schur sector of such a theory defines a vertex operator algebra (VOA) \cite{Beem:2015}. In the rank-one theories of Minahan and Nemeschansky
\cite{MinahanNemeschansky:1996,MinahanNemeschansky:1997}, the flavor groups $E_6,E_7,E_8$ give affine VOAs at levels $-3,-4,-6$.
These are the last three members of another uniform family with level
\begin{equation}
 k=-1-\frac{h^\vee}{6}.
 \label{eq:CDlevel}
\end{equation}
The 2d central charge is $c=-2(h^\vee+1)$.
The vacuum characters of all eight algebras again satisfy a family of second-order MLDEs \cite{ArakawaKawasetsu:2018,BeemRastelli:2018}. In these SCFT examples the vacuum character is the Schur index multiplied by $q^{-c/24}$.  These indices also arise at special values of the generalized Schur partition function of $\mathcal N=2$ $SU(2)$ gauge theory with four flavors \cite{DebRazamat:2026}.

The exceptional series is one edge of a larger elegant pattern. The magic triangle of Cvitanovi\'c and Deligne--Gross \cite{Cvitanovic:1981,DeligneGross:2002} organizes the centralizers of Lie subalgebras in the exceptional series (Table~\ref{tab:lie-triangle}).
Its lower right corner is the Freudenthal--Tits magic square, indexed by the four normed division algebras. In supergravity the magic square organizes the symmetries of the scalar manifolds under dimensional reduction \cite{GST:1983}. In the four magical $\mathcal N=2$ supergravities in four dimensions, the electric and magnetic charges transform under real forms of $C_3,A_5,D_6,E_7$, the last four entries in the penultimate row known as the subexceptional series.
Extending the square by ternions and sextonions gives nonreductive symmetries of dimensionally reduced supergravity Lagrangians~\cite{BorstenMarrani:2017}. In three dimensions, tensor products of super Yang--Mills multiplets reproduce the original square as the base of the magic pyramid of supergravities~\cite{AnastasiouEtAl:2019}.

For each $\mathfrak g_{\mu\nu}$ in Table~\ref{tab:lie-triangle}, let $2h_{\mu\nu}$ be the adjoint Casimir eigenvalue for the invariant form. With $d_{\mu\nu}=\dim\mathfrak g_{\mu\nu}$ one has~\cite{LeeSun:2026}
\begin{equation}
\begin{aligned}
 h_{\mu\nu}&=\mu\nu+\mu+\nu-5,\\
 d_{\mu\nu}&=\frac{12(\mu\nu-1)(h_{\mu\nu}+1)}
 {(\mu+1)(\nu+1)} .
\end{aligned}
 \label{eq:dh}
\end{equation}
At level one, Ref.~\cite{LeeSun:2026} associated 2d rational CFTs to the magic triangle. A two-parameter family of fourth-order MLDEs organizes the characters of Wess--Zumino--Witten models, compact bosons and minimal models. A universal coset relation extends the pairings in $(E_8)_1$ to the entire triangle.
A natural question is whether there is a second level at which the same commuting currents account for the full stress tensor.

In this Letter we show that the second level indeed exists and depends only on the ambient algebra. We call it the \emph{distinguished level} which is
\begin{equation}
 K_{\mu\nu}=4-\mu-\nu .
 \label{eq:level}
\end{equation}
On the exceptional edge $h_{5\rho}=6\rho=h^\vee$, so Eq.~\eqref{eq:level} reduces to Eq.~\eqref{eq:CDlevel}.
Table~\ref{tab:level-triangle} displays the resulting triangle.
We can obtain 30 negative-level conformal embeddings.
Twentyone lie on the exceptional series. The other nine occur in $D_6$ at level $-2$, $A_5$ at level $-1$ and $C_3$ at level $-1/2$.
In the rank-one $E_7$ SCFT, for example, the associated VOA admits five decompositions of its stress tensor at $-4$. We do not include cases with subalgebras at critical level, where the Sugawara construction is singular.

\lead{Commuting subalgebras}
Fix an algebra $A=\mathfrak g_{\mu\rho}$ in Table~\ref{tab:lie-triangle} and write $K_A=K_{\mu\rho}$. Column $\nu$ in the same row and row $1/\nu$ in the same column give
\begin{equation}
 B=\mathfrak g_{\nu\rho},\qquad C=\mathfrak g_{\mu,1/\nu}.
 \label{eq:paircoordinates}
\end{equation}
The subalgebras $B$ and $C$ commute in $A$ \cite{DeligneGross:2002}.
Our main result of this Letter is the following \emph{magic conformal embedding}
\begin{equation}
 (B)_{K_A}\times (C)_{K_A}\subset (A)_{K_A}.
 \label{eq:embedding}
\end{equation}
The left-hand side denotes the vertex subalgebra generated by the $B$ and $C$ currents. Although the formula applies throughout the triangle, we focus on negative levels. For simple $A$, requiring both $B$ and $C$ to be nonzero and identifying pairs related by exchange gives 29 pairs. For $E_8$, for example, $\nu=3,2,3/2,1$ give $E_7\times A_1$, $E_6\times A_2$, $F_4\times G_2$ and $D_4\times D_4$, respectively. Avoiding critical level leaves 24 pairs. When one factor is trivial, Eq.~\eqref{eq:embedding} recover six well-known conformal embeddings \cite{AdamovicPerse:2012},
such as $(G_2)_{-2}\subset (D_4)_{-2}$ and $(F_4)_{-3}\subset (E_6)_{-3}$ (Appendix~\ref{app:inventory}).

\begin{table}[t]
\caption{\label{tab:level-triangle}Distinguished levels from Eq.~\eqref{eq:level} in standard
normalization. Bold entries denote the three simple Lie
algebras at negative levels outside the exceptional series.
Here $\Hh_\ell$ denotes the rank-one Heisenberg VOA with current
normalized by $J(z)J(w)\sim\ell/(z-w)^2$. 
}
\centering
\footnotesize
\setlength{\tabcolsep}{0pt}
\renewcommand{\arraystretch}{1.50}
\newcommand{\tc}[1]{\makebox[.1175\columnwidth][c]{#1}}
\newcommand{\levelnum}[1]{\scalebox{.58}[.70]{$\textstyle #1$}}
\newcommand{\atlevel}[2]{(\mkern-1mu #1\mkern-2mu)_{\levelnum{#2}}}
\newcommand{\negfrac}[2]{-\mkern-1.5mu #1\mkern-1mu/\mkern-1mu #2}
\newcommand{\axisval}[1]{\makebox[.051\columnwidth][c]{\scriptsize$#1$}}
\begin{tabular}{@{}*{8}{c}|@{\hspace{1.5pt}}c@{}}
\toprule
\tc{} & \tc{} & \tc{} & \tc{} & \tc{} & \tc{} & \tc{} & \tc{$\atlevel{A_1}{\negfrac{4}{3}}$} & \axisval{1/3}\\
\tc{} & \tc{} & \tc{} & \tc{} & \tc{} & \tc{} & \tc{$\Hh_{\levelnum{1/2}}$} & \tc{$\atlevel{A_2}{\negfrac{3}{2}}$} & \axisval{1/2}\\
\tc{} & \tc{} & \tc{} & \tc{} & \tc{} & \tc{} & \tc{$\atlevel{A_1}{1}$} & \tc{$\atlevel{G_2}{\negfrac{5}{3}}$} & \axisval{2/3}\\
\tc{} & \tc{} & \tc{} & \tc{} & \tc{} & \tc{$\Hh^2_{\levelnum{1}}$} & \tc{$\atlevel{A_1}{0}^{3}$} & \tc{$\atlevel{D_4}{-2}$} & \axisval{1}\\
\tc{} & \tc{} & \tc{} & \tc{} & \tc{$\atlevel{A_1}{8}$} & \tc{$\atlevel{A_2}{1}$} & \tc{$\pairmark{\atlevel{C_3}{\negfrac{1}{2}}}$} & \tc{$\atlevel{F_4}{\negfrac{5}{2}}$} & \axisval{3/2}\\
\tc{} & \tc{} & \tc{} & \tc{$\Hh^2_{\levelnum{1}}$} & \tc{$\atlevel{A_2}{1}$} & \tc{$\atlevel{A_2}{0}^{2}$} & \tc{$\pairmark{\atlevel{A_5}{-1}}$} & \tc{$\atlevel{E_6}{-3}$} & \axisval{2}\\
\tc{} & \tc{$\Hh_{\levelnum{1/2}}$} & \tc{$\atlevel{A_1}{1}$} & \tc{$\atlevel{A_1}{0}^{3}$} & \tc{$\pairmark{\atlevel{C_3}{\negfrac{1}{2}}}$} & \tc{$\pairmark{\atlevel{A_5}{-1}}$} & \tc{$\pairmark{\atlevel{D_6}{-2}}$} & \tc{$\atlevel{E_7}{-4}$} & \axisval{3}\\
\tc{$\atlevel{A_1}{\negfrac{4}{3}}$} & \tc{$\atlevel{A_2}{\negfrac{3}{2}}$} & \tc{$\atlevel{G_2}{\negfrac{5}{3}}$} & \tc{$\atlevel{D_4}{-2}$} & \tc{$\atlevel{F_4}{\negfrac{5}{2}}$} & \tc{$\atlevel{E_6}{-3}$} & \tc{$\atlevel{E_7}{-4}$} & \tc{$\atlevel{E_8}{-6}$} & \axisval{5}\\
\midrule
\tc{\scriptsize$1/3$} & \tc{\scriptsize$1/2$} & \tc{\scriptsize$2/3$} & \tc{\scriptsize$1$} & \tc{\scriptsize$3/2$} & \tc{\scriptsize$2$} & \tc{\scriptsize$3$} & \tc{\scriptsize$5$} & \axisval{\nu\mkern-2mu\backslash\mkern-2mu\mu}\\
\bottomrule
\end{tabular}
\end{table}

\lead{The conformal embedding}
In the simple affine VOA $(A)_k$, the Sugawara stress tensor and central charge are
\begin{equation}
 T_A=\frac{g_{ab}:J^aJ^b:}{2(k+h_A)},\qquad
 c_A=\frac{k\,d_A}{k+h_A}.
 \label{eq:sug}
\end{equation}
Here $J^a$ are currents and $g_{ab}$ is the inverse invariant metric. Long roots of $A$ have squared length two.
For a simple subalgebra of Dynkin index $I$, the induced level in standard normalization is $Ik$ and $h=h^\vee/I$.
The indices are $3,2,8$ at positions $(3,2/3)$, $(2,3/2)$, $(3/2,3/2)$ and their transposes, respectively, and one elsewhere.
For abelian factors $h=0$.

The embedding is conformal if
\begin{equation}
 T_A=T_B+T_C .
 \label{eq:conformal}
\end{equation}
By Adamovi\'c--Per\v{s}e's criterion \cite{AdamovicPerse:2012,AdamovicKacMFP:2016},
the identity holds precisely when all currents in the orthogonal complement of $B\oplus C$ have conformal weight one with respect to $T_B+T_C$.

At $k=1$ the contributions from $B$ and $C$ are $\nu/(1+\nu)$ and $1/(1+\nu)$ \cite{LeeSun:2026}.
The quadratic Casimir eigenvalues are independent of level $k$.
Hence the conformal weight at level $k$ is
\begin{equation}
 w(k)=\frac{1}{1+\nu}
 \left[\frac{\nu(1+h_B)}{k+h_B}+
       \frac{1+h_C}{k+h_C}\right].
 \label{eq:w}
\end{equation}
Substitution of Eq.~\eqref{eq:dh} gives the factorization
\begin{equation}
 w(k)-1=-\frac{(k-1)(k-K_A)}{(k+h_B)(k+h_C)} .
 \label{eq:wfactor}
\end{equation}
The two zeros of the numerator are independent of $\nu$.
The first gives the level-one magic coset of Ref.~\cite{LeeSun:2026}. At the second,
\begin{equation}
 K_A+h_B=\nu(\rho+1)-(\mu+1)=-\nu(K_A+h_C).
 \label{eq:shift}
\end{equation}
When $\nu=(\mu+1)/(\rho+1)$ both denominators vanish and $w(k)$ has a pole at $K_A$. This occurs for $D_4^2$ in $E_8$, $C_3\times G_2$ in $E_7$, $A_2^3$ in $E_6$,
$A_1^4$ in $D_4$ and $A_1^6$ in $D_6$. In the remaining 24 cases the two terms in Eq.~\eqref{eq:w} have opposite signs. One conformal weight is negative and the other
exceeds one.

\lead{Five conformal embeddings in $(E_7)_{-4}$}
The construction recovers known conformal embeddings of maximal reductive subalgebras \cite{AdamovicKacMFP:2016,AKMFP:2018} and also gives embeddings
of nonmaximal subalgebras. For example, writing $T[G_k]$
for the Sugawara stress tensor of the $G$ currents at level
$k$ and $\Hh$ for a free boson, we obtain
\begin{equation}
\begin{aligned}
 T[(E_7)_{-4}]
 &=T[\Hh]+T[(E_6)_{-4}]\\
 &=T[(A_1)_{-12}]+T[(F_4)_{-4}]\\
 &=\sum_{i=1}^3 T[(A_1)_{-4}^{(i)}]+T[(D_4)_{-4}]\\
 &=T[(A_5)_{-4}]+T[(A_2)_{-4}]\\
 &=T[(D_6)_{-4}]+T[(A_1)_{-4}] .
\end{aligned}
 \label{eq:five}
\end{equation}
The third equality comes from $\nu=1$ and the inclusion
$A_1^3\oplus D_4\subset A_1\oplus D_6$.
Each of the three eight-dimensional representations of $D_4$ couples to a different pair of doublets. All 96 complementary currents have weight $-3/4+7/4=1$. The three $A_1$ factors contribute $18$ to the central charge and $D_4$ contributes $-56$, giving the required $-38$.

\begingroup
\abovedisplayskip=7pt plus 1pt
\belowdisplayskip=7pt plus 1pt
Three further nonmaximal embeddings involve two abelian currents. Taking $\nu=1,2,1$, respectively, gives
\begin{equation}
\begin{aligned}
 \Hh^2\times (D_4)_{-3}&\ \subset\ (E_6)_{-3},\\
 \Hh^2\times (A_2)_{-2}&\ \subset\ (D_4)_{-2},\\
 \Hh^2\times (A_1)_{-1}^{\,3}&\ \subset\ (A_5)_{-1}.
\end{aligned}
 \label{eq:four}
\end{equation}

The last of these is one of three embeddings in $(A_5)_{-1}$. They can be read off from the six-dimensional defining representation. Splitting it into three doublets gives $\Hh^2\times (A_1)_{-1}^3$, with two relative charges.
Splitting it into two triplets gives $\Hh\times (A_2)_{-1}^2$.
Taking the tensor product $\mathbb C^3\otimes\mathbb C^2$ gives $(A_2)_{-2}\times (A_1)_{-3}$~\cite{AKMFP:2018}.
All three realize the same stress tensor with $c=-7$.

\lead{VOAs from 4d $\mathcal N=2$ SCFTs}
Four-dimensional flavor moment maps give rise to two-dimensional currents. The flavor and conformal central charges obey \cite{Beem:2015}
\begin{equation}
 k_{\rm 2d}=-k_{\rm 4d}/2,\qquad c_{\rm 2d}=-12c_{\rm 4d}.
 \label{eq:4d2d}
\end{equation}
Besides the three Minahan--Nemeschansky theories, the $(A_1,A_3)$ and $(A_1,D_4)$ Argyres--Douglas theories give $(A_1)_{-4/3}$ and $(A_2)_{-3/2}$
\cite{BuicanNishinaka:2016,CordovaShao:2016}, and $SU(2)$ gauge theory with four flavors gives $(D_4)_{-2}$ \cite{Beem:2015}.
Three free hypermultiplets realize $L_{-1/2}(C_3)$ as the even subalgebra of their symplectic bosons.

For the rank-one $E_8$ theory, $k_{\rm 4d}=12$ and $c_{\rm 4d}=31/6$. All three conformal embeddings give $c_{\rm 2d}=-62$. In $(E_8)_{-6}$ both $F_4$ and $G_2$
have level $-6$. The 182 currents in the $(26,7)$ have weight
\begin{equation}
 w(k)=\frac{6}{k+9}+\frac{2}{k+4}.
 \label{eq:example}
\end{equation}
The familiar sum $3/5+2/5$ at level one becomes $2-1$ at level $-6$~\cite{AKMFP:2018,Koca:1981}. The central charges of the two factors are now $-104$ and $42$.

Is the commutant $\mathcal C$ of the affine $G_2$ subalgebra still  generated by the $F_4$ currents? Denote $X^{ai}$ for the $(26,7)$ currents.
The invariant cubic tensor $d$ of $F_4$ gives the fields
\begin{equation}
 W^a=d^a{}_{bc}\,\delta_{ij}:X^{bi}X^{cj}: .
 \label{eq:extra}
\end{equation}
These 26 fields of weight-2 lie in the $27000$ of $E_8$ and have regular operator products with all $G_2$ currents.
At weight 2, derivatives and normally ordered products of the $F_4$ currents span $52\oplus\operatorname{Sym}^2(52)$, which contains no $26$. Thus $\mathcal C$ strictly contains the affine $F_4$ subalgebra. 
% We find
% \begin{equation}
%  \operatorname{Tr}_{\mathcal C}q^{L_0}
%  =1+52q+1456q^2+28\,912q^3+O(q^4).
%  \label{eq:commchar}
% \end{equation}
In fact we find the 52 $F_4$ currents and the 26 weight-2 fields $W^a$ form a minimal strong generating set for $\mathcal C$.

\endgroup
\begingroup
\setlength{\parskip}{3pt plus 1pt}
\lead{Branching rules}
Table~\ref{tab:24pairs} lists the 24 embeddings. In 15 cases the vacuum module is completely reducible. For example, in $L_{-5/2}(F_4)$ the restrictions to $C_3\times A_1$ and $A_2\times A_2$ have respectively one and $m+1$ affine primary multiplets at grade $m$. The restriction to $G_2\times A_1$ has nine indecomposable summands in all.

In each of the nine nonsemisimple cases, the Virasoro zero modes $L_0^B$ and $L_0^C$ have Jordan blocks. On a two-dimensional invariant subspace they act as
\begin{equation}
 L_0^B=bI-N,\qquad L_0^C=cI+N,\qquad N^2=0\ne N .
 \label{eq:opposite}
\end{equation}
For $F_4\times G_2$ in $E_8$ this occurs at grade seven, with $(b,c)=(17,-10)$. The nilpotent parts cancel in $L_0=L_0^B+L_0^C$, so the vacuum character cannot detect the extension.

\lead{Outlook}
Ten of the eleven simple Lie algebras at negative levels in Table~\ref{tab:level-triangle} give quasi-lisse affine VOAs \cite{ArakawaMoreau:2018,AdamovicDaiSun:2026}.
Their associated varieties have finitely many symplectic leaves, so their vacuum characters satisfy MLDEs \cite{ArakawaKawasetsu:2018}. The associated variety of $L_{-1}(A_5)$ contains a continuous family of semisimple orbits \cite{ArakawaMoreau:2017}. It is intriguing to understand why this only one stands out.

It is natural to ask whether the magic conformal embedding holds for the extended magic triangle \cite{LeeSun:2026}. 
At level one, the point $(5,1/4)$ in the extended triangle corresponds to the Lee--Yang model \cite{LeeSun:2026}.
At the same point Eqs.~\eqref{eq:dh} and \eqref{eq:level} give $h=3/2$, $d=1$ and $K=-5/4$. The first two values are the dual Coxeter number and superdimension of $\mathfrak{osp}(1|2)$. Then Eq.~\eqref{eq:embedding} suggests the conformal embedding
$$
(A_1)_{-5/4} \subset (\mathfrak{osp}(1|2))_{-5/4},
$$
which was indeed proved in \cite{CreutzigKanadeLiuRidout:2019,RidoutSnaddenWood:2018}. 
%Both sides have central charge $-5$.

The intermediate exceptional series occupies the row $(4,\rho)$ of the extended triangle~\cite{LeeSun:2026,LeeSunWang:2024}.
Its level-one characters coincide with Ramond characters of the minimal $W$-algebras $W_{-\rho}(\mathfrak g_{5\rho},f_\theta)$ studied by Kawasetsu~\cite{Kawasetsu:2018}.
Does the magic conformal embedding also hold for this series?

\begin{acknowledgments}
\lead{Acknowledgments}
KS thanks D.~Adamovi\'c for inspiring discussion.
KL is supported in part by the BIMSA start-up fund and the Beijing Natural Science Foundation International Scientist Project No.~IS25024. KS is supported by China NSF grant No.~1250010384.

\lead{AI disclosure} This is a continuation of the authors' previous work \cite{LeeSun:2026}. The authors find Eq.~\eqref{eq:embedding} and then use AI to check various cases. OpenAI's ChatGPT is used for calculation and manuscript preparation.
\end{acknowledgments}

\endgroup
\label{main:end}
\onecolumngrid
\clearpage
\appendix
\setcounter{secnumdepth}{1}

\begin{table*}[!ht]
\caption{\label{tab:24pairs}The 24 conformal embeddings at negative levels. The last column gives the branching rule.
A star indicates that the restriction is not completely reducible.
The underlined factor in the simple quotient of $U$ is not quasi-lisse.
For $A_1^3$, $2_i$ denotes the doublet of the $i$th factor and $(8_{12},8_{13},8_{23})=(8_v,8_s,8_c)$.}
\centering\small
\renewcommand{\arraystretch}{1.28}
\setlength{\tabcolsep}{2pt}
\begin{tabular*}{\linewidth}{@{\extracolsep{\fill}}lllllc@{}}
\toprule
$(\mu,\rho;\nu)$ & $A$ at level $K_A$ & Subalgebra $B\times C$ & Complement & $(w_B,w_C)$ & Rule\\
\midrule
$(5,5;3)$ & $(E_8)_{-6}$ & $(E_7)_{-6}\times \underline{(A_1)_{-6}}$ & $(56,2)$ & $(19/16,-3/16)$ & \eqref{eq:s01}$^{*}$\\
$(5,5;2)$ &  & $(E_6)_{-6}\times \underline{(A_2)_{-6}}$ & $(27,\bar3)+(\bar{27},3)$ & $(13/9,-4/9)$ & \eqref{eq:s02}$^{*}$\\
$(5,5;3/2)$ &  & $(F_4)_{-6}\times \underline{(G_2)_{-6}}$ & $(26,7)$ & $(2,-1)$ & \eqref{eq:s03}$^{*}$\\
\addlinespace[1.1pt]
$(5,3;1/2)$ & $(E_7)_{-4}$ & $\underline{\Hh}\times (E_6)_{-4}$ & $27_{\pm}$ & $(-1/12,13/12)$ & \eqref{eq:s04}\\
$(5,3;2/3)$ &  & $\underline{(A_1)_{-12}}\times (F_4)_{-4}$ & $(3,26)$ & $(-1/5,6/5)$ & \eqref{eq:s05}$^{*}$\\
$(5,3;1)$ &  & $\underline{(A_1)_{-4}^{3}}\times (D_4)_{-4}$ & $\sum_{i<j}(2_i,2_j;8_{ij})$ & $(-3/4,7/4)$ & \eqref{eq:s06}$^{*}$\\
$(5,3;2)$ &  & $\underline{(A_5)_{-4}}\times (A_2)_{-4}$ & $(15,\bar3)+(\bar{15},3)$ & $(7/3,-4/3)$ & \eqref{eq:s07}\\
$(5,3;3)$ &  & $(D_6)_{-4}\times \underline{(A_1)_{-4}}$ & $(32,2)$ & $(11/8,-3/8)$ & \eqref{eq:s08}$^{*}$\\
\addlinespace[1.1pt]
$(5,2;1)$ & $(E_6)_{-3}$ & $\underline{\Hh^2}\times (D_4)_{-3}$ & $\sum_{\sigma=v,s,c}(8_\sigma)_{\pm}$ & $(-1/6,7/6)$ & \eqref{eq:s09}\\
$(5,2;3/2)$ &  & $\underline{(A_2)_{-6}}\times (G_2)_{-3}$ & $(8,7)$ & $(-1,2)$ & \eqref{eq:s10}$^{*}$\\
$(5,2;3)$ &  & $\underline{(A_5)_{-3}}\times (A_1)_{-3}$ & $(20,2)$ & $(7/4,-3/4)$ & \eqref{eq:s11}\\
\addlinespace[1.1pt]
$(5,3/2;3/2)$ & $(F_4)_{-5/2}$ & $\underline{(A_1)_{-20}}\times (G_2)_{-5/2}$ & $(5,7)$ & $(-1/3,4/3)$ & \eqref{eq:s12}$^{*}$\\
$(5,3/2;2)$ &  & $\underline{(A_2)_{-5}}\times (A_2)_{-5/2}$ & $(6,\bar3)+(\bar6,3)$ & $(-5/3,8/3)$ & \eqref{eq:s13}\\
$(5,3/2;3)$ &  & $\underline{(C_3)_{-5/2}}\times (A_1)_{-5/2}$ & $(14',2)$ & $(5/2,-3/2)$ & \eqref{eq:s14}\\
\addlinespace[1.1pt]
$(5,1;2)$ & $(D_4)_{-2}$ & $\underline{\Hh^2}\times (A_2)_{-2}$ & $3(3_{\pm})$ & $(-1/3,4/3)$ & \eqref{eq:s15}\\
\addlinespace[1.1pt]
$(5,2/3;3)$ & $(G_2)_{-5/3}$ & $\underline{(A_1)_{-5}}\times (A_1)_{-5/3}$ & $(4,2)$ & $(-5/4,9/4)$ & \eqref{eq:s16}\\
\addlinespace[1.1pt]
$(5,1/2;3)$ & $(A_2)_{-3/2}$ & $\underline{\Hh}\times (A_1)_{-3/2}$ & $2_{\pm}$ & $(-1/2,3/2)$ & \eqref{eq:s17}\\
\addlinespace[1.1pt]
$(3,3;1/2)$ & $(D_6)_{-2}$ & $\underline{\Hh}\times (A_5)_{-2}$ & $15_{\pm}$ & $(-1/6,7/6)$ & \eqref{eq:s18}\\
$(3,3;2/3)$ &  & $\underline{(A_1)_{-6}}\times (C_3)_{-2}$ & $(3,14)$ & $(-1/2,3/2)$ & \eqref{eq:s19}$^{*}$\\
\addlinespace[1.1pt]
$(3,2;1)$ & $(A_5)_{-1}$ & $\underline{\Hh^2}\times (A_1)_{-1}^{3}$ & $\sum_{i<j}(2_i,2_j)_{\pm}$ & $(-1/2,3/2)$ & \eqref{eq:s20}\\
$(3,2;3/2)$ &  & $\underline{(A_2)_{-2}}\times (A_1)_{-3}$ & $(8,3)$ & $(3,-2)$ & \eqref{eq:s21}\\
$(3,2;2)$ &  & $(A_2)_{-1}^{2}\times\underline{\Hh}$ & $(3,\bar3)+(\bar3,3)$ & $(4/3,-1/3)$ & \eqref{eq:s22}\\
\addlinespace[1.1pt]
$(3,3/2;3/2)$ & $(C_3)_{-1/2}$ & $\underline{(A_1)_{-4}}\times (A_1)_{-3/2}$ & $(5,3)$ & $(-3,4)$ & \eqref{eq:s23}\\
$(3,3/2;2)$ &  & $(A_2)_{-1}\times\underline{\Hh}$ & $6_{\pm}$ & $(5/3,-2/3)$ & \eqref{eq:s24}\\
\bottomrule
\end{tabular*}
\end{table*}
\twocolumngrid

\section{Conformal embeddings and notation}
\label{app:inventory}
Table~\ref{tab:24pairs} lists the subalgebras in the order of Eq.~\eqref{eq:paircoordinates}. The two contributions to $w(K_A)$ are denoted by $w_B$ and $w_C$. We write
$14=R_{C_3}(\omega_2)$, $14'=R_{C_3}(\omega_3)$,
$15=\Lambda^2\mathbb C^6$ and $20=\Lambda^3\mathbb C^6$.
A subscript $\pm$ includes both a multiplet and its conjugate with opposite charges. The charge vectors are given in
Appendix~\ref{app:simple}.

Let $L_k(G;\lambda)$ denote the irreducible affine module of finite highest weight $\lambda$, with $L_k(G;0)=L_k(G)$.
For a multiset $S$, let $L_k(G;S)=\bigoplus_{\lambda\in S}L_k(G;\lambda)$.
We use Bourbaki numbering for Dynkin labels and write $m$ for $m\omega$ in $A_1$. All positive modes of the $B$ and $C$ currents annihilate an affine primary for both factors.

\newpage
\lead{Embeddings with one trivial factor}
With $B=0$ or $C=0$ we recover six known conformal embeddings at negative levels. Their branching rules are~\cite{AdamovicPerse:2012,AdamovicKacMFP:2016,AKMFP:2018,Arakawa:2016}
\begin{align}
 L_{-3}(E_6)&=L_{-3}(F_4;\{0,\omega_4\}),\label{eq:b1}\\
 L_{-5/2}(F_4)&=L_{-5/2}(D_4;\{0,\omega_1,\omega_3,\omega_4\}),\label{eq:b2}\\
 L_{-2}(D_4)&=L_{-2}(G_2;\{0,\omega_1,\omega_1,\omega_2\}),\label{eq:b3}\\
 L_{-5/3}(G_2)&=L_{-5/3}(A_2;\{0,\omega_1,\omega_2\}),\label{eq:b4}\\
 L_{-1}(A_5)&=L_{-1}(C_3;\{0,\omega_2\}),\label{eq:b5}\\
 L_{-1/2}(C_3)&=\bigoplus_{\substack{\epsilon_i=0,1\\ \sum_i\epsilon_i\ {\rm even}}}
 \bigotimes_{i=1}^3 L_{-1/2}(A_1;\epsilon_i).
 \label{eq:b6}
\end{align}

\onecolumngrid
\clearpage
\twocolumngrid
\section{Completely reducible restrictions}
\label{app:simple}
Write $P_k(m)=L_k(A_1;m)$, $Q_k(a,b)=L_k(A_2;a,b)$
and $\Fock_\xi^{[\ell]}$ for the Heisenberg Fock module of charge $\xi$ and level $\ell$. All multiplicities are one except in Eq.~\eqref{eq:s15}.

\lead{Simple factors}\label{sec:simple1}
Set $\lambda_{ab}=a\omega_2+b\omega_4$ for $A_5$.
\begin{align}
 L_{-3}(E_6)&=\bigoplus_{m\geq0}
 L_{-3}(A_5;m\omega_3)\otimes P_{-3}(m),\label{eq:s11}\\
 L_{-5/2}(F_4)&=\bigoplus_{m\geq0}
 L_{-5/2}(C_3;m\omega_3)\otimes P_{-5/2}(m),\label{eq:s14}\\
 L_{-5/3}(G_2)&=\bigoplus_{m\geq0}
 P_{-5}(3m)\otimes P_{-5/3}(m),\label{eq:s16}\\
 L_{-1/2}(C_3)&=\bigoplus_{m\geq0}
 P_{-4}(4m)\otimes P_{-3/2}(2m),\label{eq:s23}\\
 L_{-4}(E_7)&=\bigoplus_{a,b\geq0}
 L_{-4}(A_5;\lambda_{ab})\otimes Q_{-4}(b,a),\label{eq:s07}\\
 L_{-5/2}(F_4)&=\bigoplus_{a,b\geq0}
 Q_{-5}(2b,2a)\otimes Q_{-5/2}(a,b).\label{eq:s13}
\end{align}
For Eq.~\eqref{eq:s16} see Ref.~\cite{AdamovicMilas:2026}.
Equation~\eqref{eq:s23} is the even part of the symplectic
boson decomposition~\cite{AKMFP:2018}.
In Eq.~\eqref{eq:s13}, conjectured in Ref.~\cite{AdamovicMilas:2026},
Sec.~10(1), the first $A_2$ is the short-root factor.
For $A_2\times A_1\subset A_5$~\cite{AKMFP:2018},
\begin{equation}\label{eq:s21}
 L_{-1}(A_5)=
 \bigoplus_{(a,b,r)\in I}
 Q_{-2}(a,b)\otimes P_{-3}(2r).
\end{equation}
The set $I$ consists of nonnegative integer triples with
$$
 a\equiv b\pmod3,\quad |a-b|\leq 3r\leq \min(2a+b,a+2b).
$$

\lead{One Heisenberg current}\label{sec:charges1}
For $s\in\mathbb Z$ put $s_\pm=\max(\pm s,0)$,
$\lambda_s^{ij}=s_+\omega_i+s_-\omega_j$ and $M_s=Q_{-1}(s_+,s_-)$.
With charge generators $\omega_7^\vee$ and
$\operatorname{diag}(I_6,-I_6)$, respectively~\cite{AdamovicKacMFP:2016},
\begin{align}
 L_{-4}(E_7)&=\bigoplus_{s\in\mathbb Z}
 \Fock_s^{[-6]}\otimes L_{-4}(E_6;\lambda_s^{16}),\label{eq:s04}\\
 L_{-2}(D_6)&=\bigoplus_{s\in\mathbb Z}
 \Fock_{2s}^{[-12]}\otimes L_{-2}(A_5;\lambda_s^{24}).\label{eq:s18}
\end{align}
The two triplets in the defining representation of $A_5$
have charges $\pm1$. For $C_3$ the triplet has charge $+1$~\cite{AdamovicKacMFP:2016,AdamovicPerseFusion:2014,AdamovicMilas:2018}.
\begin{align}
 L_{-1}(A_5)&=\bigoplus_{s\in\mathbb Z}
 M_s\otimes M_{-s}\otimes\Fock_{2s}^{[-6]},\label{eq:s22}\\
 L_{-1/2}(C_3)&=\bigoplus_{s\in\mathbb Z}
 M_{2s}\otimes\Fock_{2s}^{[-3]}.\label{eq:s24}
\end{align}
For $J=\tfrac13\operatorname{diag}(1,1,-2)$ we have~\cite{Creutzig:2017,AdamovicCreutzigGenraYang:2020},
\begin{equation}\label{eq:s17}
 L_{-3/2}(A_2)=
 \bigoplus_{\substack{m\in\mathbb Z\\j\geq0}}
 \Fock_m^{[-1]}\otimes P_{-3/2}(|m|+2j).
\end{equation}

\lead{Two Heisenberg currents}\label{sec:charges2}
Write $D(\lambda)=L_{-3}(D_4;\lambda)$. The charges of
the three octets of weights $\omega_i$ are $\pm u_i$,
$i=1,3,4$, with $|u_i|=1$ and $u_1+u_3+u_4=0$.
For $0\ne\gamma\in\Gamma=\mathbb Z u_1+\mathbb Z u_3$,
write $\gamma=au_i-bu_j$ with $a,b\ge0$, $i\ne j$.
Set $\lambda_\gamma=a\omega_i+b\omega_j$ and count each
charge once.
\begin{equation}\label{eq:s09}
\begin{split}
 L_{-3}(E_6)&=\Fock_0^{[-3]}\otimes\bigl(D(0)\oplus D(\omega_2)\bigr)\\
 &\quad{}\oplus\!\!\bigoplus_{0\ne\gamma\in\Gamma}
 \Fock_\gamma^{[-3]}\otimes D(\lambda_\gamma).
\end{split}
\end{equation}
For $A_5$ let $\mathbf q\in\mathbb Z^3$ and
$\mathbf j\in\mathbb Z_{\ge0}^3$. The Fock module
$\Fock_{\mathbf q}$ has charges $(q_1-q_2,q_2-q_3)$ and
Gram matrix $\bigl(\begin{smallmatrix}-4&2\\2&-4\end{smallmatrix}\bigr)$.
The restriction is~\cite{AdamovicKacMFP:2016}
\begin{equation}\label{eq:s20}
 L_{-1}(A_5)=
 \bigoplus_{\substack{\mathbf q,\,\mathbf j\\\sum_i q_i=0}}
 \Fock_{\mathbf q}\otimes
 \bigotimes_{i=1}^3 P_{-1}(|q_i|+2j_i).
\end{equation}

For $A_2\subset D_4$ see Ref.~\cite{Gaiotto:2019} for a related character expansion and Ref.~\cite{BKK2024}, Prop.~2.13, for the $D_4$ character. Take
$\Phi^+_{D_4}=\{e_i\pm e_j:i<j\le4\}$,
$\Phi^+_{A_2}=\{e_i-e_j:i<j\le3\}$ and
$\Psi^+=\Phi^+_{D_4}\setminus\Phi^+_{A_2}$, $\Psi=\Psi^+\cup(-\Psi^+)$.
For $z\in Q_D=\{z\in\mathbb Z^4:\sum_i z_i\in2\mathbb Z\}$ put
$$
\begin{aligned}
 a&=z_1-z_2,\quad b=z_2-z_3,\\
 m&=\tfrac12\sum_i z_i,\quad n=m-z_4,\\
 \xi&=\tfrac{m+n}{3}(e_1+e_2+e_3)+(m-n)e_4,\\
 H&=\tfrac13[a^2+ab+b^2+3(a+b)-m^2-n^2+mn].
\end{aligned}
$$
With $\rho=(3,2,1,0)$ and $\alpha=e_1+e_3$ define
$$
\begin{aligned}
 \mathcal A(x)&=\sum_{w\in W(D_4)}\det(w)e^{wx-\rho},\\
 D(q)&=2\prod_{\beta\in\Psi^+}(1-e^{-\beta})
       \prod_{j\ge1}\prod_{\beta\in\Psi}(1-q^je^\beta),\\
 \mathcal B(q)&=\sum_{\gamma\in Q_D}(1+(\alpha,\gamma))
 q^{2|\gamma|^2+(\rho,\gamma)}
 \frac{\mathcal A(\rho+4\gamma)}{D(q)}.
\end{aligned}
$$
With multiplicity $c_z=[q^H e^z]\mathcal B(q)$ we obtain
\begin{equation}\label{eq:s15}
 L_{-2}(D_4)=
 \bigoplus_{\substack{z\in Q_D,\ a,b\geq0\\H\in\mathbb Z_{\geq0}}}
 \bigl(\Fock_\xi^{[-2]}\otimes Q_{-2}(a,b)\bigr)^{\oplus c_z}.
\end{equation}

%\newpage
\section{Nonsemisimple restrictions}
\label{app:ns}
Write $V=L_{K_A}(A)$ and order the factors $D\times S$
so that $K_A+h_D>0>K_A+h_S$. Let $\mathcal L(\lambda\mid\mu)$
denote the tensor product of irreducible affine modules
of finite highest weights $\lambda,\mu$ at the levels of
Table~\ref{tab:24pairs}. Each direct summand is indecomposable,
with multiplicity one unless specified. Indices are
nonnegative integers unless stated otherwise.

For $X=D,S$, let $V^X[r]$ be the sum of generalized
$L_0^X$-eigenspaces with eigenvalues in $r+\mathbb Z$.
Let $P_S(\Lambda)$ be the projection commuting with both
affine actions specified as follows. On each generalized
$L_0^D$-eigenspace the irreducible affine $S$-subquotients
of its image have finite highest weights in $\Lambda$ and
those of its kernel have weights outside $\Lambda$.

\lead{$E_7\times A_1$ and $D_6\times A_1$}
Put $T_{st}=\mathcal L(s\lambda\mid t)$ with
$\lambda=\omega_7,\omega_6$, respectively. The $D_6$
currents generate a nonsimple vertex algebra~\cite{AKMPP:2020}.
Let $E$ and $O$ denote the nonnegative even and odd integers,
and set $R=\{4j+3\mid j\ge0\}$.
For the first pair set $M_c=V^S[(1-c)/16]$ for $c=1,4,9$.
For the second set $M_{\rm e}=P_S(E)V$. Then
\begin{align}
 L_{-6}(E_8)&=M_1\oplus M_4\oplus M_9
 \oplus\bigoplus_{s\in R}T_{ss},\label{eq:s01}\\
 L_{-4}(E_7)&=M_{\rm e}\oplus\bigoplus_{s\in O}T_{ss}.\label{eq:s08}
\end{align}

For $M_c$ order the nonnegative solutions of
$(s+1)^2\equiv c\pmod{16}$ as $s_0<s_1<\cdots$.
For $M_{\rm e}$ take $s_i=2i$. Write
$Z_a=\bigoplus_{i\ge0}T_{s_{i+a},s_i}$.
Each $M$ is self-contragredient with Loewy layers
$Z_1$, $Z_0\oplus Z_2$, $Z_1$ from head to socle.

\lead{Finite direct sums}
In the next three cases the factor $S=(A_1)_{-\ell-2}$ has even Dynkin labels $2t$.
For $0\le j<\ell/2$ define
$$
 \begin{aligned}
 I_{\ell,j}&=\{t\ge0\mid t\equiv j\ \text{or}\ -j-1\pmod{\ell}\},\\
 M_{\ell,j}&=P_S(2I_{\ell,j})V.
 \end{aligned}
$$
For $D=F_4,C_3,G_2$, respectively, we obtain
\begin{align}
 L_{-4}(E_7)&=\bigoplus_{j=0}^4 M_{10,j},\label{eq:s05}\\
 L_{-2}(D_6)&=M_{4,0}\oplus M_{4,1},\label{eq:s19}\\
 L_{-5/2}(F_4)&=\bigoplus_{j=0}^8 M_{18,j}.\label{eq:s12}
\end{align}

\lead{$D_4\times A_1^3$}
For $\{i,j,k\}=\{1,2,3\}$ with $j<k$ let $N_i(b,c)$ be the $L_{-4}(A_1;b)\otimes L_{-4}(A_1;c)$ isotypic component for factors $j,k$. Then
\begin{equation}
 L_{-4}(E_7)=P_S(E^3)V\oplus
    \bigoplus_{\substack{1\le i\le3\\ b,c\in O}} N_i(b,c).
 \label{eq:s06}
\end{equation}

\lead{$E_6\times A_2$}
Let $Q$ and $W$ be the root lattice and Weyl group of $A_2$. In Dynkin coordinates set
$$
 \begin{aligned}
 \mathcal T&=\{1,2,3\}^2\setminus\{(2,2),(3,3)\},\\
 \Lambda_\xi&=\{(u,v)\mid (u+1,v+1)\in W\xi+3Q\}.
 \end{aligned}
$$
For $Y_{pq}=L_{-6}(A_2;3p+2,3q+2)$, let
$U_{pq}=\operatorname{Hom}_S(Y_{pq},V)$, where the maps commute with
the affine $S$ modes. The branching is
\begin{equation}
 L_{-6}(E_8)=\bigoplus_{\xi\in\mathcal T} P_S(\Lambda_\xi)V
 \oplus\bigoplus_{p,q\ge0}U_{pq}\otimes Y_{pq}.
 \label{eq:s02}
\end{equation}
The $U_{pq}$ are indecomposable. Their irreducibility is open.

\lead{$G_2\times A_2$}
For $i,j,k\ge1$ and $v\ge0$ let
$T_{i,j,k,v}=\mathcal L(3k-1,v\mid 3i-1,3j-1)$. Then
\begin{equation}
 L_{-3}(E_6)=V^S[0]\oplus
 \bigoplus_{\substack{i,j,k\ge1\\v\ge0}}
 (T_{i,j,k,v})^{\oplus m_{i,j,k,v}}.
 \label{eq:s10}
\end{equation}
Both orders of $i,j$ occur. For $a=\min(i,j)$,
$b=\max(i,j)$ and $d=b+\max(0,a-k)$ the multiplicity is
\begin{equation}
 m_{i,j,k,v}=\#\bigl(\mathbb Z\cap(k,k+v+1]\cap(d,a+b]\bigr).
 \label{eq:g2a2mult}
\end{equation}

\lead{$F_4\times G_2$}
Set $N_r=V^D[r]$ for
$D=(F_4)_{-6}$ and write $X_{pq}=\mathcal L(0,0,a,b\mid b,a)$
for $a=2p-1$ and $b=6q-1$. Then
\begin{equation}
 L_{-6}(E_8)=N_0\oplus N_{1/3}\oplus N_{1/2}
 \oplus\bigoplus_{p,q\ge1}X_{pq}.
 \label{eq:s03}
\end{equation}


\begin{thebibliography}{38}
\interlinepenalty=10000

\bibitem{Cvitanovic:2008}
P.~Cvitanovi\'{c},
\emph{Group Theory: Birdtracks, Lie's, and Exceptional Groups} (Princeton
University Press, Princeton, 2008).

\bibitem{Deligne:1996}
P.~Deligne,
La s\'{e}rie exceptionnelle de groupes de {Lie},
C. R. Acad. Sci. Paris S\'{e}r. I Math. \textbf{322}, 321 (1996).

\bibitem{MathurMukhiSen:1988}
S.~Mathur, S.~Mukhi, and A.~Sen,
On the classification of rational conformal field theories,
Phys. Lett. B \textbf{213}, 303 (1988).

\bibitem{KimSong:2025}
H.~Kim and J.~Song,
\href{https://arxiv.org/abs/2412.20015}{A family of vertex algebras
from Argyres--Douglas theory},
\href{https://doi.org/10.21468/SciPostPhys.19.6.144}{SciPost Phys.
\textbf{19}, 144 (2025)}.

\bibitem{Beem:2015}
C.~Beem, M.~Lemos, P.~Liendo, W.~Peelaers, L.~Rastelli, and B.~C. van Rees,
Infinite chiral symmetry in four dimensions,
\href{https://arxiv.org/abs/1312.5344}{Commun. Math. Phys. \textbf{336}, 1359
(2015)}.

\bibitem{MinahanNemeschansky:1996}
J.~A. Minahan and D.~Nemeschansky,
An {$N=2$} superconformal fixed point with {$E_6$} global symmetry,
\href{https://doi.org/10.1016/S0550-3213(96)00552-4}{Nucl. Phys. B \textbf{482},
142 (1996)}.

\bibitem{MinahanNemeschansky:1997}
J.~A. Minahan and D.~Nemeschansky,
Superconformal fixed points with {$E_n$} global symmetry,
\href{https://doi.org/10.1016/S0550-3213(97)00039-4}{Nucl. Phys. B \textbf{489},
24 (1997)}.

\bibitem{ArakawaKawasetsu:2018}
T.~Arakawa and K.~Kawasetsu,
Quasi-lisse vertex algebras and modular linear differential equations, in
\href{https://doi.org/10.1007/978-3-030-02191-7_2}{\emph{Lie Groups, Geometry,
and Representation Theory}}, Progress in Mathematics, Vol.~326
(Birkh\"{a}user/Springer, Cham, 2018), pp.~41--57.

\bibitem{BeemRastelli:2018}
C.~Beem and L.~Rastelli,
Vertex operator algebras, {Higgs} branches, and modular differential equations,
\href{https://doi.org/10.1007/JHEP08(2018)114}{J. High Energy Phys. 08 (2018)
114}.

\bibitem{DebRazamat:2026}
A.~Deb and S.~S.~Razamat,
\href{https://arxiv.org/abs/2506.13764}{Generalized Schur partition
functions and RG flows},
\href{https://doi.org/10.1103/ldxd-2jm5}{Phys. Rev. D
\textbf{113}, 045011 (2026)}.

\bibitem{Cvitanovic:1981}
P.~Cvitanovi\'{c},
Negative dimensions and {$E_7$} symmetry,
\href{https://doi.org/10.1016/0550-3213(81)90262-5}{Nucl. Phys. B \textbf{188},
373 (1981)}.

\bibitem{DeligneGross:2002}
P.~Deligne and B.~H. Gross,
On the exceptional series, and its descendants,
\href{https://doi.org/10.1016/S1631-073X(02)02590-6}{C. R. Math. Acad. Sci.
Paris \textbf{335}, 877 (2002)}.

\bibitem{GST:1983}
M.~G\"unaydin, G.~Sierra, and P.~K. Townsend,
Exceptional supergravity theories and the magic square,
\href{https://doi.org/10.1016/0370-2693(83)90108-9}{Phys. Lett. B \textbf{133},
72 (1983)}.

\bibitem{BorstenMarrani:2017}
L.~Borsten and A.~Marrani,
A kind of magic,
\href{https://doi.org/10.1088/1361-6382/aa8fe2}{Class. Quantum Grav.
\textbf{34}, 235014 (2017)}.

\setlength{\itemsep}{1pt plus 1pt minus 1pt}
\bibitem{AnastasiouEtAl:2019}
A.~Anastasiou, L.~Borsten, M.~J. Duff, A.~Marrani, S.~Nagy, and M.~Zoccali,
The {Mile High} magic pyramid, in
\href{https://doi.org/10.1090/conm/721/14497}{\emph{Nonassociative Mathematics
and its Applications}}, Contemporary Mathematics, Vol.~721 (American
Mathematical Society, Providence, RI, 2019), pp.~1--27.

\bibitem{LeeSun:2026}
K.~Lee and K.~Sun,
2d conformal field theories on {Magic Triangle},
\href{https://arxiv.org/abs/2601.04162}{arXiv:2601.04162 [hep-th]} (2026).

\bibitem{AdamovicPerse:2012}
D.~Adamovi\'{c} and O.~Per\v{s}e,
Some general results on conformal embeddings of affine vertex operator algebras,
\href{https://doi.org/10.1007/s10468-011-9305-4}{Algebr. Represent. Theory
\textbf{16}, 51 (2013)}.

\bibitem{AdamovicKacMFP:2016}
D.~Adamovi\'{c}, V.~G. Kac, P.~M\"{o}seneder Frajria, P.~Papi, and O.~Per\v{s}e,
Finite vs infinite decompositions in conformal embeddings,
\href{https://doi.org/10.1007/s00220-016-2672-1}{Commun. Math. Phys.
\textbf{348}, 445 (2016)}.

\bibitem{AKMFP:2018}
D.~Adamovi\'{c}, V.~G. Kac, P.~M\"{o}seneder Frajria, P.~Papi, and O.~Per\v{s}e,
On classification of non-equal rank affine conformal embeddings and
applications,
\href{https://doi.org/10.1007/s00029-017-0386-7}{Selecta Math. (N.S.)
\textbf{24}, 2455 (2018)}.

\bibitem{BuicanNishinaka:2016}
M.~Buican and T.~Nishinaka,
On the superconformal index of {Argyres--Douglas} theories,
\href{https://doi.org/10.1088/1751-8113/49/1/015401}{J. Phys. A \textbf{49},
015401 (2016)}.

\bibitem{CordovaShao:2016}
C.~C\'{o}rdova and S.-H. Shao,
{Schur} indices, {BPS} particles, and {Argyres--Douglas} theories,
\href{https://doi.org/10.1007/JHEP01(2016)040}{J. High Energy Phys. 01 (2016)
040}.

\bibitem{Koca:1981}
M.~Koca,
{$E_8$} generators as bilinear fermions and its maximal subgroups,
\href{https://doi.org/10.1103/PhysRevD.24.2645}{Phys. Rev. D \textbf{24}, 2645
(1981)}.

\bibitem{ArakawaMoreau:2018}
T.~Arakawa and A.~Moreau,
{Joseph} ideals and lisse minimal {$W$}-algebras,
\href{https://doi.org/10.1017/S1474748016000025}{J. Inst. Math. Jussieu
\textbf{17}, 397 (2018)}.

\bibitem{AdamovicDaiSun:2026}
D.~Adamovi\'{c}, X.~Dai, and K.~Sun,
Classification of quasi-lisse simple affine vertex algebras,
\href{https://arxiv.org/abs/2611.12723}{arXiv:2611.12723 [math.RT]} (2026).

\bibitem{ArakawaMoreau:2017}
T.~Arakawa and A.~Moreau,
Sheets and associated varieties of affine vertex algebras,
\href{https://doi.org/10.1016/j.aim.2017.08.039}{Adv. Math. \textbf{320}, 157
(2017)}.

\bibitem{CreutzigKanadeLiuRidout:2019}
T.~Creutzig, S.~Kanade, A.~Liu, and D.~Ridout,
Cosets, characters and fusion for admissible-level {$\mathfrak{osp}(1|2)$}
minimal models,
\href{https://doi.org/10.1016/j.nuclphysb.2018.10.022}{Nucl. Phys. B
\textbf{938}, 22 (2019)}.

\bibitem{RidoutSnaddenWood:2018}
D.~Ridout, J.~Snadden, and S.~Wood,
An admissible level {$\widehat{\mathfrak{osp}}(1|2)$}-model: modular
transformations and the {Verlinde} formula,
\href{https://doi.org/10.1007/s11005-018-1097-5}{Lett. Math. Phys. \textbf{108},
2363 (2018)}.

\bibitem{LeeSunWang:2024}
K.~Lee, K.~Sun, and H.~Wang,
\href{https://arxiv.org/abs/2403.14311}{On intermediate exceptional series},
\href{https://doi.org/10.1007/s11005-024-01861-5}{Lett. Math. Phys.
\textbf{114}, 113 (2024)}.

\bibitem{Kawasetsu:2018}
K.~Kawasetsu,
$W$-algebras with non-admissible levels and the Deligne exceptional series,
\href{https://doi.org/10.1093/imrn/rnw240}{Int. Math. Res. Not.
\textbf{2018}(3), 641--676 (2018)}.

\bibitem{Arakawa:2016}
T.~Arakawa,
Rationality of admissible affine vertex algebras in the category {$\mathcal O$},
\href{https://arxiv.org/abs/1207.4857}{Duke Math. J. \textbf{165}, 67 (2016)}.

\bibitem{AdamovicMilas:2026}
D.~Adamovi\'{c} and A.~Milas,
Vertex algebras related to regular representations of $\mathrm{SL}_2$,
\href{https://doi.org/10.1016/j.aim.2025.110763}{Adv. Math. \textbf{487}, 110763
(2026)}.

\bibitem{AdamovicPerseFusion:2014}
D.~Adamovi\'{c} and O.~Per\v{s}e,
Fusion rules and complete reducibility of certain modules for affine {Lie}
algebras,
\href{https://doi.org/10.1142/S021949881350062X}{J. Algebra Appl. \textbf{13},
1350062 (2014)}.

\bibitem{AdamovicMilas:2018}
D.~Adamovi\'{c} and A.~Milas,
On some vertex algebras related to {$V_{-1}(\mathfrak{sl}(n))$} and their
characters,
\href{https://doi.org/10.1007/s00031-020-09617-w}{Transform. Groups \textbf{26},
1 (2021)}.

\bibitem{Creutzig:2017}
T.~Creutzig,
$W$-algebras for Argyres--Douglas theories,
\href{https://doi.org/10.1007/s40879-017-0156-2}{Eur. J. Math. \textbf{3}, 659
(2017)}.

\bibitem{AdamovicCreutzigGenraYang:2020}
D.~Adamovi\'{c}, T.~Creutzig, N.~Genra, and J.~Yang,
The vertex algebras {$\mathcal{R}^{(p)}$} and {$\mathcal{V}^{(p)}$},
\href{https://doi.org/10.1007/s00220-021-03950-1}{Commun. Math. Phys.
\textbf{383}, 1207 (2021)}.

\bibitem{Gaiotto:2019}
D.~Gaiotto,
Twisted compactifications of 3d $\mathcal N=4$ theories and conformal blocks,
\href{https://doi.org/10.1007/JHEP02(2019)061}{J. High Energy Phys. 02 (2019)
061}.

\bibitem{BKK2024}
R.~Bezrukavnikov, V.~Kac, and V.~Krylov,
Subregular nilpotent orbits and explicit character formulas for modules over
affine {Lie} algebras,
\href{https://arxiv.org/abs/2209.08865}{Pure Appl. Math. Q. \textbf{20}, 81
(2024)}.

\bibitem{AKMPP:2020}
D.~Adamovi\'{c}, V.~G. Kac, P.~M\"{o}seneder Frajria, P.~Papi, and O.~Per\v{s}e,
An application of collapsing levels to the representation theory of affine
vertex algebras,
\href{https://doi.org/10.1093/imrn/rny237}{Int. Math. Res. Not. \textbf{2020},
4103 (2020)}.

\par\kern-\prevdepth
\end{thebibliography}
\end{document}